\documentclass[11pt,a4paper,oneside]{article}
\usepackage[T1]{fontenc}
\usepackage{lmodern}
\usepackage[a4paper,left=30mm,right=25mm,top=25mm,bottom=25mm]{geometry}
\usepackage{amsmath,amssymb,bm}
\usepackage{graphicx,booktabs,array}
\usepackage{siunitx}
\usepackage{microtype}
\usepackage[numbers,sort&compress]{natbib}
\usepackage{authblk}
\usepackage[font=small,labelfont=bf]{caption}
\usepackage[hidelinks]{hyperref}
\hypersetup{pdfauthor={E. Araujo-Gutiérrez, L. Rincón, S. Gravelle}}

\title{Self-diffusion in CO$_2$ as a quality criterion for molecular dynamics trajectories}
\author[1]{E.~Araujo-Gutiérrez}
\author[2]{L.~Rincón}
\author[3]{S.~Gravelle}
\affil[1]{Instituto Especializado de Estudios Superiores Loyola, IEESL, San Cristóbal 91000, República Dominicana}
\affil[2]{Grupo de Qu\'{\i}mica Computacional y Te\'{o}rica, Departamento de Ingeniería Química, Universidad San Francisco de Quito, Diego de Robles y V\'{\i}a Interoce\'{a}nica, Quito 170901, Ecuador}
\affil[3]{Univ. Grenoble Alpes, CNRS, LIPhy, 38000, Grenoble, France}
\affil[ ]{Corresponding author: \href{mailto:enaraujo@ipl.edu.do}{enaraujo@ipl.edu.do}}
\date{}

\begin{document}
\maketitle
\begin{abstract}

The self-diffusion coefficient, \(D\), is assessed as a quality criterion for CO$_2$ molecular dynamics trajectories across dilute-vapor, compressed-liquid, and supercritical conditions. System-size effects, interaction models, diffusion estimators, and Yeh--Hummer corrections are examined. For \(N=1024\), selected models reproduce experimental \(D\) with mean deviations of \(4.55\)--\(5.56\%\) at \(1~\mathrm{atm}\), while an independent Bukowski-based classical estimate gives \(1.97\%\). In dense fluids, corrected simulations capture the temperature and pressure dependence of \(D\); the Zmpitas--Gross modified Stokes--Einstein relation gives mean deviations of \(3.8\%\) at \(333~\mathrm{K}\) and \(5.3\%\) at \(200~\mathrm{MPa}\), supporting \(D\) as a diagnostic of numerical consistency and model transferability.
\end{abstract}


\noindent\smallskip{\small Published version: \textit{Chemical Physics Letters} \textbf{902}, 143148 (2027). DOI: \href{https://doi.org/10.1016/j.cplett.2026.143148}{10.1016/j.cplett.2026.143148}.}

\section{Introduction}

Accurate determination of the thermodynamic and transport properties of carbon dioxide (CO$_2$) over broad temperature and pressure ranges is essential for numerous scientific and engineering applications\cite{nikolai2019supercritical}. In particular, the use of CO$_2$ under near-critical and supercritical conditions in separation, extraction, and processing technologies continues to motivate interest in its transport behavior\cite{mccaig2016supercritical,menlyadiev2019extraction,kohli2019applications}. 

Molecular dynamics (MD) provides a direct computational approach for investigating transport properties from the microscopic dynamics of a fluid\cite{frenkel2023understanding}. Among these properties, the self-diffusion coefficient, (D), can be obtained from molecular trajectories and is particularly sensitive to the physical and numerical details of the simulation. In this work, (D) is investigated as a diagnostic observable for assessing the numerical convergence and physical consistency of MD results. We consider two regions of the CO$_2$ phase diagram for which reliable reference data are available: the dilute-vapor region along the (1 atm) isobar, for which experimental reference data were tabulated by Liang and Tsai, who also reported high-precision molecular dynamics calculations\cite{liang2010prediction}, and the dense-fluid region, including compressed-liquid and supercritical conditions, for which experimental self-diffusion data were reported by Gro{\ss} et al.\cite{gross1998self}.

The determination of \(D\) from molecular simulations is particularly sensitive to the choice of the interaction model \(u(r_{ij})\), the number of molecules (N), the sampling time, and the numerical procedure used to extract \(D\) from the trajectory. A comparison of seven CO$_2$ models by Aimoli et al.\cite{aimoli2014transport} showed that molecular representation and force-field parameterization affect the accuracy of transport-property predictions, including \(D\).  For dilute-vapor CO$_2$, Liang and Tsai used a modified Bukowski (BUK) \textit{ab initio} intermolecular potential and obtained self-diffusion coefficients with a mean deviation of \(2.32\%\) from experimental data. To reduce statistical uncertainty, they averaged \(100\) independent trajectories of \(60\)--\(140~\mathrm{ns}\), depending on temperature, corresponding to a total sampling time on the order of \(10~\mu\mathrm{s}\) per state point \cite{liang2010prediction}. For dense-fluid CO$_2$, Zhong et al.\cite{zhong2015molecular} calculated \(D\) between \(10\) and \(200~\mathrm{MPa}\) and at temperatures between \(223\) and \(450~\mathrm{K}\), using fully flexible molecular models and production trajectories of \(3~\mathrm{ns}\) after a \(3~\mathrm{ns}\) re-equilibration stage. For dense-fluid states simulated under periodic boundary conditions, hydrodynamic finite-size effects lead to an underestimation of \(D\), which can be corrected using the Yeh--Hummer relation \cite{yeh2004system,celebi2021finite}. For CO$_2$, Moultos et al.\cite{moultos2016system} showed that the calculated self-diffusion coefficient scales linearly with the inverse box length and that the Yeh--Hummer correction is consistent with extrapolation to the infinite-system-size limit. This correction is not applied in the dilute-vapor region considered here; instead, the dependence of \(D\) on \(N\) is evaluated directly from the molecular dynamics results.

The purpose of this work is not simply to recalculate self-diffusion coefficients of CO$_2$ already available in the literature, but to establish a controlled protocol for their determination by molecular dynamics. Because previous studies were developed for different objectives, they employ different interaction models, system sizes, sampling times, diffusion estimators, and treatments of finite-size effects. Consequently, direct comparisons do not always allow deviations arising from the interaction model to be distinguished from those associated with finite-time sampling or finite system size\cite{maginn2019best}. The protocol proposed here is therefore based on the explicit selection of the system size \(N\), the evaluation and selection of the interaction model \(u(r_{ij})\), the identification of a long-time diffusive regime within \(3~\mathrm{ns}\) production trajectories, and the consistent comparison of the simulation results with available reference data and theoretical estimates.

This protocol is applied to dilute-vapor CO$_2$ along the \(1~\mathrm{atm}\) isobar from \(300\) to \(1000~\mathrm{K}\), and to dense-fluid CO$_2$ along the \(200~\mathrm{MPa}\) isobar from \(223\) to \(450~\mathrm{K}\) and the \(333~\mathrm{K}\) isotherm from \(20\) to \(200~\mathrm{MPa}\). Six CO$_2$ interaction models are evaluated within a rigid three-site molecular representation. The self-diffusion coefficient is determined from the mean-square displacement (MSD) in all thermodynamic regions, whereas the velocity autocorrelation function (VACF) is additionally evaluated in the dilute-vapor region as a complementary consistency check. In the vapor region, the molecular dynamics results are compared with the reference values of Liang and Tsai and with two dilute-gas theoretical estimates: a Chapman--Enskog calculation using the Neufeld collision-integral correlation\cite{neufeld1972empirical}, and the classical-trajectory calculation of Bock et al. based on the Bukowski et al. CO$_2$--CO$_2$ potential energy surface \cite{bock2002calculation,bukowski1999intermolecular}. In the dense-fluid region, the molecular dynamics results are compared with the experimental data of Gro{\ss} et al. and with the original modified Stokes--Einstein relation of Zmpitas and Gross, based on residual-entropy scaling and used without reparameterization \cite{zmpitas2021modified}. The Yeh--Hummer relation is further used to estimate the minimum system size required to keep the hydrodynamic finite-size contribution below a prescribed relative tolerance.

\section{Methods}
\subsection{Simulation details}

All simulations were performed in the canonical ensemble using the LAMMPS \texttt{rigid/nvt} integrator with a Nos\'e--Hoover thermostat. Temperature damping times of \(1.0~\mathrm{ps}\) and \(10.0~\mathrm{ps}\) were used during equilibration and production, respectively. All CO$_2$ molecules were treated as rigid linear three-site molecules throughout the simulations. This common rigid representation was adopted to provide a controlled comparison of the intermolecular interaction parameterizations and to avoid introducing molecular flexibility as an additional model-dependent variable in the evaluation of the translational self-diffusion coefficient. Although the Cygan\cite{Cygan-potential} and Zhu\cite{Zhu-potential} models were originally formulated as flexible molecular models, their intermolecular parameterizations and equilibrium molecular geometries were retained here within the same rigid-body treatment used for all models.

\begin{sloppypar}
The interaction models considered were EPM2\cite{harris1995carbon}, TraPPE\cite{potoff2001vapor}, and TraPPE--UA\cite{potoff1999molecular}. The remaining models were Cygan\cite{Cygan-potential}, Zhang--Duan (ZD)\cite{ZD-potential}, and Zhu\cite{Zhu-potential}. Long-range electrostatic interactions were evaluated using the particle--particle particle--mesh (PPPM) method with a relative accuracy of \(10^{-5}\). The short-range cutoff radius \(r_{\mathrm c}\) used for each interaction model is reported in Table~\ref{tb:potentials}. A time step of \(1~\mathrm{fs}\) was used, with \(1~\mathrm{ns}\) of equilibration followed by a \(3~\mathrm{ns}\) production trajectory. All simulations were performed using LAMMPS\cite{thompson2022lammps}.
\end{sloppypar} 

\begin{table}[!htbp]

\caption{\label{tb:potentials} Intermolecular parameters and rigid geometries used in the CO$_2$ simulations. All models were represented as linear three-site molecules. Cygan and Zhu, originally flexible, were treated here using their equilibrium geometries. TraPPE--UA employs an Exp-6 potential with \(\alpha=14.0\); the remaining models use Lennard--Jones 12--6 interactions. Energies are given as \(\varepsilon/k_B\) in K, distances in \AA, and charges in units of \(e\).}

\begingroup
\centering
\small
\renewcommand{\arraystretch}{1.05}

\begin{tabular*}{0.98\columnwidth}
{@{\extracolsep{\fill}}lrrrrrr@{}}
\toprule
&
{\small EPM2} &
{\small TraPPE} &
{\small TraPPE--UA} &
{\small Cygan} &
{\small ZD} &
{\small Zhu} \\
\midrule

$\varepsilon_{\mathrm C}/k_B$
 & 28.129 & 27.000 & 29.070 & 28.144 & 28.845 & 28.140 \\

$\sigma_{\mathrm C}$
 & 2.757 & 2.800 & 2.753 & 2.800 & 2.792 & 2.800 \\

$\varepsilon_{\mathrm O}/k_B$
 & 80.507 & 79.000 & 83.200 & 80.380 & 82.656 & 80.370 \\

$\sigma_{\mathrm O}$
 & 3.033 & 3.050 & 3.029 & 3.028 & 3.000 & 3.028 \\

$r_{\mathrm{CO}}^{0}$
 & 1.149 & 1.160 & 1.1433 & 1.162 & 1.163 & 1.162 \\

$q_{\mathrm C}$
 & 0.6512 & 0.7000 & 0.6466 & 0.6512 & 0.5888 & 0.6516 \\

$q_{\mathrm O}$
 & -0.3256 & -0.3500 & -0.3233 & -0.3256 & -0.2944 & -0.3258 \\

$r_{\mathrm c}$
 & 12.0 & 12.0 & 14.0 & 12.0 & 12.0 & 12.0 \\

\bottomrule
\end{tabular*}

\par
\endgroup
\end{table}

\subsubsection{Simulation box and reference states}

For the vapor-phase simulations, denoted here as V-CO$_2$, state points corresponding to the \(1~\mathrm{atm}\) isobar were considered over the temperature interval from \(300\) to \(1000~\mathrm{K}\). Although the simulations were performed in the canonical ensemble, the corresponding pressure was used to define the reference density and hence the fixed simulation volume. The cubic box length was obtained from the ideal-gas relation \(L=(N k_{\mathrm B}T/P)^{1/3}\), where \(N\) is the number of CO$_2$ molecules, \(k_{\mathrm B}\) is Boltzmann's constant, \(T\) is the temperature, and \(P=1~\mathrm{atm}\).

For the dense-fluid simulations, comprising compressed-liquid and supercritical states, the \(200~\mathrm{MPa}\) isobar was studied at \(223\), \(243\), \(273\), \(298\), \(333\), \(373\), \(424\), and \(450~\mathrm{K}\). The \(333~\mathrm{K}\) isotherm was studied at \(20\), \(30\), \(50\), \(100\), \(150\), and \(200~\mathrm{MPa}\), with the state point at \(333~\mathrm{K}\) and \(200~\mathrm{MPa}\) common to both thermodynamic paths. For each state point, the fixed cubic box length was determined from the reference molar volume as \(L=(V_{\mathrm m}N/N_{\mathrm A})^{1/3}\), where \(V_{\mathrm m}\) is the reference molar volume and \(N_{\mathrm A}\) is Avogadro's constant. Reference values of molar volume and viscosity were taken from the NIST Chemistry WebBook\cite{nistWebbook}, whenever available; the molar-volume values are based on the Span--Wagner equation of state\cite{span1996new}. For the state points at \(223\) and \(243~\mathrm{K}\), for which the required properties were not available from the WebBook, the corresponding values were obtained using CoolProp 8.0.0\cite{bell2014pure}.

\subsection{Selection criteria for \texorpdfstring{\(N\)}{N}}

To investigate finite-size effects in V-CO$_2$, the EPM2 interaction model was used as a reference because it is one of the most widely used molecular models for CO$_2$\cite{harris1995carbon}. Simulations were performed at \(300~\mathrm{K}\) and \(1~\mathrm{atm}\) using system sizes \(N=2^n\), with \(n=\{5,6,\ldots,12\}\), corresponding to \(N=\{32,64,\ldots,4096\}\). The selected system size was the smallest \(N\leq4096\) satisfying \(\lvert D_{\mathrm{ref}}-D_{\mathrm{MD}}\rvert/D_{\mathrm{ref}}<0.10\), where \(D_{\mathrm{ref}}\) is the experimental self-diffusion coefficient tabulated by Liang and Tsai\cite{liang2010prediction}, and \(D_{\mathrm{MD}}\) is the MSD-based value obtained in the present simulations. This criterion yielded \(N=1024\) for the dilute-vapor simulations.

For the dense-fluid region, finite-size effects were evaluated at two representative state points: \(333~\mathrm{K}\) and \(20~\mathrm{MPa}\) along the isotherm, and \(450~\mathrm{K}\) and \(200~\mathrm{MPa}\) along the isobar. In this regime, hydrodynamic finite-size effects were explicitly considered using the Yeh--Hummer correction.

The Yeh--Hummer correction for the diffusion coefficient in a finite system with a cubic simulation box is given by

\begin{equation}
D(\infty)=D(L)+\frac{\xi k_{\mathrm B}T}{6\pi\eta L},
\label{eq:YH}
\end{equation}

where \(D(L)\) is the diffusion coefficient obtained in a cubic box of side length \(L\), \(D(\infty)\) is the corresponding infinite-system estimate, \(\eta\) is the shear viscosity, and \(\xi=2.837297\) for a cubic box under periodic boundary conditions\cite{yeh2004system}. Because the correction term is positive, neglecting it leads to an underestimation of the infinite-system diffusion coefficient.

Let \(\varepsilon_D\) denote the maximum relative finite-size contribution tolerated in \(D\). By imposing \(\lvert D(\infty)-D(L)\rvert/D_{\mathrm{ref}} \leq\varepsilon_D\), the minimum box length is

\begin{equation}
L_{\min}=
\frac{\xi k_{\mathrm B}T}
{6\pi\eta D_{\mathrm{ref}}\varepsilon_D}.
\label{eq:Lmin}
\end{equation}

For the dense-fluid states, where the simulation box was defined from the reference molar volume \(V_{\mathrm m}\), the molecular number density is \(\rho_N=N_{\mathrm A}/V_{\mathrm m}\). The corresponding minimum number of molecules is therefore

\begin{equation}
N_{\min}^{(\mathrm{dense})}
=
\frac{N_{\mathrm A}}{V_{\mathrm m}}
\left(
\frac{\xi k_{\mathrm B}T}
{6\pi\eta D_{\mathrm{ref}}\varepsilon_D}
\right)^3.
\label{eq:Nmin_dense}
\end{equation}

Using Eq.~\eqref{eq:Nmin_dense} with \(\varepsilon_D=0.10\), the estimated minimum system sizes are \(N_{\min}\approx760\) at \(333~\mathrm{K}\) and \(20~\mathrm{MPa}\), and \(N_{\min}\approx947\) at \(450~\mathrm{K}\) and \(200~\mathrm{MPa}\). Therefore, within the sequence \(N=2^n\), the first common system size satisfying the finite-size criterion at both state points is \(N=1024\). For V-CO$_2$ at \(300~\mathrm{K}\) and \(1~\mathrm{atm}\), the same hydrodynamic estimate yields \(N_{\min}<1\), indicating that this criterion is not meaningful for selecting the system size in the dilute-vapor regime under the present conditions.

\subsection{Selection criteria for \texorpdfstring{\(u(r_{ij})\)}{u(rij)}}

The six interaction models considered in this work were selected to represent different strategies in the development and parametrization of classical three-site descriptions of CO$_2$. EPM2 was adopted as a reference model because it is a widely used reparameterization of the original EPM potential, developed to improve vapor--liquid coexistence and critical properties \cite{harris1995carbon}. TraPPE--UA\cite{potoff1999molecular} employs an exponential-6 (Exp-6) short-range repulsive--dispersive interaction, whereas TraPPE\cite{potoff2001vapor} retains a Lennard--Jones 12--6 form and was developed with emphasis on phase-equilibrium transferability. The Zhang--Duan (ZD) model\cite{ZD-potential} represents a later reoptimization of the rigid three-site description against a broader set of thermodynamic, structural, and dynamic properties.

The Zhu\cite{Zhu-potential} and Cygan\cite{Cygan-potential} models were originally developed with explicit intramolecular flexibility. Zhu was developed with particular emphasis on supercritical CO$_2$ properties, whereas Cygan was designed to describe structural, vibrational, interfacial, and bulk thermodynamic behavior. In the present work, however, all six interaction models were implemented using the same rigid linear three-site representation. For Cygan and Zhu, the published intermolecular parameterizations and equilibrium molecular geometries were retained, while their intramolecular degrees of freedom were constrained by the common rigid-body treatment. This choice provides a controlled comparison of the intermolecular parameterizations without introducing molecular flexibility as an additional model-dependent variable in the evaluation of the translational self-diffusion coefficient.

No intermolecular parameter was reoptimized. After establishing \(N=1024\) as the system size for the subsequent calculations, all six interaction models were first evaluated at \(300~\mathrm{K}\) and \(1~\mathrm{atm}\) under the same simulation protocol. Their performance was quantified using the signed relative deviation \(\delta_D=100(D_{\mathrm{ref}}-D_{\mathrm{MD}})/D_{\mathrm{ref}}\), where \(D_{\mathrm{MD}}\) was obtained from the mean-square displacement (MSD), as described in the following subsection, and \(D_{\mathrm{ref}}=0.1192~\mathrm{cm^2\,s^{-1}}\) is the experimental reference value at \(300~\mathrm{K}\) and \(1~\mathrm{atm}\) tabulated by Liang and Tsai\cite{liang2010prediction}. Model selection was based on the magnitude of this deviation, \(\lvert\delta_D\rvert\). At this dilute-vapor screening state, EPM2, ZD, and Zhu yielded the three smallest absolute deviations and were therefore selected, without further reparameterization, for the complete \(1~\mathrm{atm}\) isobar from \(300\) to \(1000~\mathrm{K}\).

For the dense-fluid region, all six interaction models were independently evaluated at \(450~\mathrm{K}\) and \(200~\mathrm{MPa}\) using \(N=1024\), with the Yeh--Hummer finite-size correction applied to \(D\). In this case, model selection was not based exclusively on the numerical ranking at the single screening state. Cygan and Zhu were retained among the high-performing models after application of the finite-size correction, whereas EPM2 was retained as a reference model because of its widespread use in molecular simulations of CO$_2$ \cite{harris1995carbon,zhong2015molecular}. EPM2, Cygan, and Zhu were then applied, without reparameterization, to every state point along the \(200~\mathrm{MPa}\) isobar and the \(333~\mathrm{K}\) isotherm. Their performance away from the screening state was used to assess the transferability of the intermolecular parameterizations across compressed-liquid and supercritical conditions.

\subsection{Transport-property calculations}

The self-diffusion coefficient was determined from the molecular center-of-mass trajectories using the Einstein relation based on the mean-square displacement (MSD),

\begin{equation}
D=\lim_{t\to\infty}\frac{1}{2dt}
\left\langle
\left|\mathbf{r}(t)-\mathbf{r}(0)\right|^2
\right\rangle
=
\frac{1}{2d}
\left.
\frac{\mathrm{d}}{\mathrm{d}t}
\left\langle\Delta r^2(t)\right\rangle
\right|_{t\to\infty},
\label{eq:msd}
\end{equation}

where \(\mathbf{r}(t)\) denotes the molecular center-of-mass position and \(d=3\) is the dimensionality of the system. The MSD formulation was used to determine \(D\) at all thermodynamic state points considered in this work. For all state points, the long-time diffusive regime was identified from the logarithmic dependence of the MSD on time, for which a slope approaching unity is expected. The diffusion coefficient was then obtained from a linear fit to the MSD over the \(2\)--\(3~\mathrm{ns}\) interval.

For V-CO$_2$, the self-diffusion coefficient was additionally evaluated from the Green--Kubo relation based on the velocity autocorrelation function (VACF),

\begin{equation}
D=\frac{1}{d}\int_{0}^{\infty}
\left\langle
\mathbf{v}(t)\cdot\mathbf{v}(0)
\right\rangle\,\mathrm{d}t,
\label{eq:vacf_integral}
\end{equation}

where \(\mathbf{v}(t)\) denotes the molecular center-of-mass velocity. The VACF was used only as an independent consistency check for V-CO$_2$; all reported values of \(D\) were obtained from the MSD. This choice follows recommended practice for self- diffusivity, since the Einstein approach requires identification of the diffusive regime, whereas the Green--Kubo formulation requires finer temporal sampling and a well-converged VACF integral, which is sensitive to long-time statistical noise \cite{maginn2019best}.

For V-CO$_2$, the molecular dynamics results were also compared with two dilute-gas theoretical estimates. The Chapman--Enskog approximation was evaluated using the collision-integral correlation of Neufeld et al.\cite{poling2001properties,neufeld1972empirical}, whereas the classical- trajectory results of Bock et al., based on the Bukowski et al.\ CO$_2$--CO$_2$ potential energy surface, were used as a second theoretical reference \cite{bock2002calculation,bukowski1999intermolecular}. For the dense-fluid region, the molecular dynamics results were compared with the experimental NMR data of Groß et al.\cite{gross1998self} and with the modified Stokes--Einstein relation of Zmpitas and Gross\cite{zmpitas2021modified}, applied using its original parametrization without adjustment to the present CO$_2$ data. Details of the theoretical estimates are provided in the Supplementary Information.

\section{Results and discussion}

\subsection{Vapor-phase self-diffusion}

For the dilute-vapor region, the analysis was carried out in two stages. First, the system size and the interaction models were screened at \(300~\mathrm{K}\) and \(1~\mathrm{atm}\), using the experimental self-diffusion coefficient tabulated by Liang and Tsai as the reference value\cite{liang2010prediction}. Second, the selected interaction models were applied, to the complete \(1~\mathrm{atm}\) isobar from \(300\) to \(1000~\mathrm{K}\).

\begin{figure}[!htb]
\centering
\includegraphics[width=0.84\linewidth]{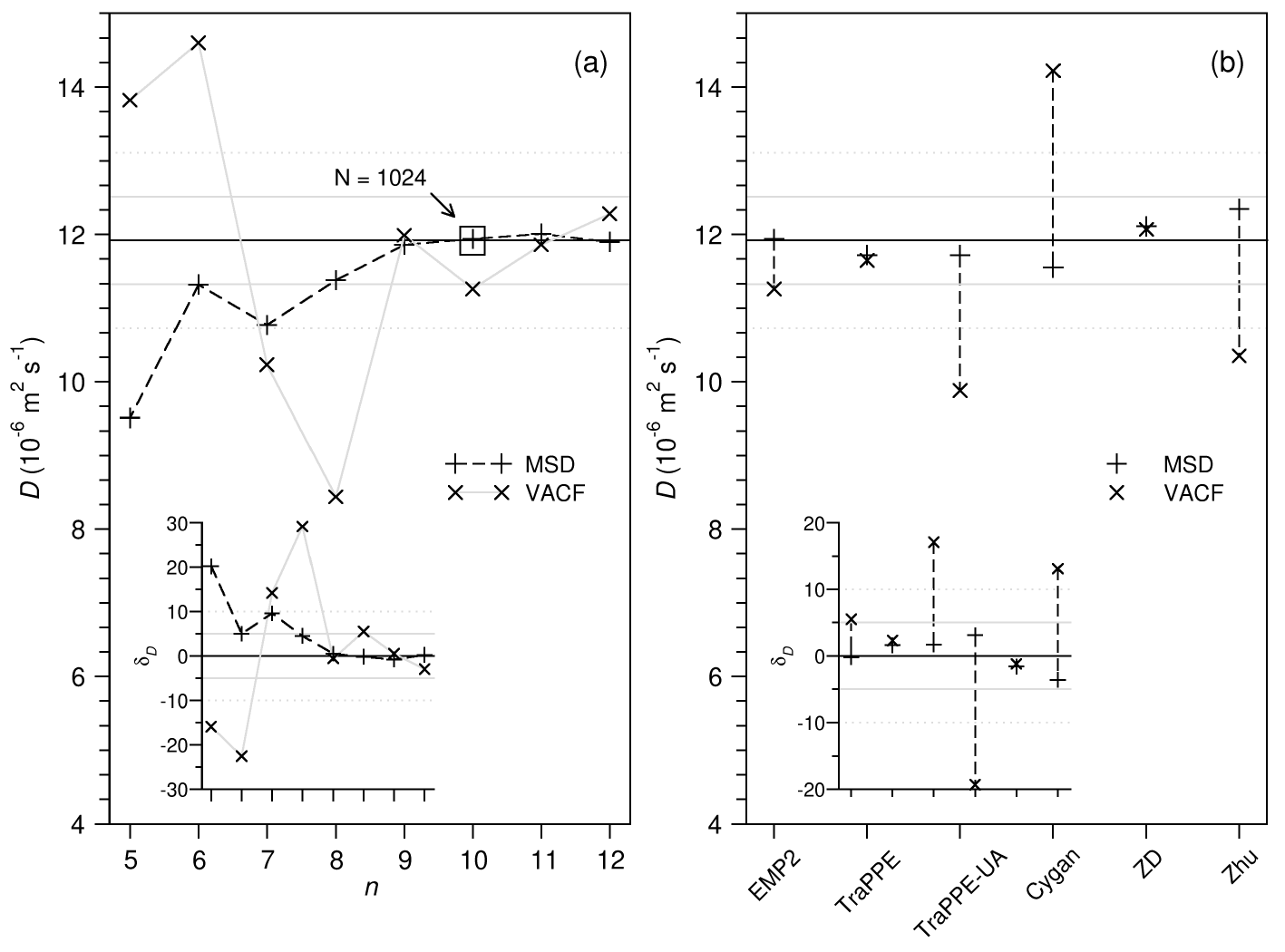}
\caption{Selection of simulation parameters for vapor CO$_2$ (V-CO$_2$) at \(300~\mathrm{K}\) and \(1~\mathrm{atm}\). (a) Finite-size dependence of the self-diffusion coefficient, \(D\), for EPM2, with \(n=\log_2 N\) (\(N=32\)--4096); the selected size \(N=1024\) is indicated. (b) Comparison of \(D\) at \(N=1024\) for the six interaction models. MSD and VACF estimates are shown in both panels. The black horizontal line denotes the experimental reference value, \(D_{\mathrm{ref}}\), from Liang and Tsai\cite{liang2010prediction}. Insets show the signed relative percentage error, \(\delta_D=100(D_{\mathrm{ref}}-D)/D_{\mathrm{ref}}\); gray solid and dotted lines mark \(\pm5\%\) and \(\pm10\%\), respectively.}
\label{fig:V-CO2.N}
\end{figure}

Figure~\ref{fig:V-CO2.N}(a) shows the dependence of the self-diffusion coefficient on system size at \(300~\mathrm{K}\) and \(1~\mathrm{atm}\), using EPM2 as the reference interaction model calculated from the MSD and VACF. Pronounced variations in \(D\) are observed for the smallest systems, whereas the deviation from \(D_{\mathrm{ref}}\) decreases substantially as \(N\) increases. The dependence on system size becomes considerably weaker from \(N=512\) onward, and \(N=1024\) is the first system size satisfying the prescribed \(\lvert D_{\mathrm{ref}}-D_{\mathrm{MD}}\rvert/D_{\mathrm{ref}} <0.10\) criterion. This system size was therefore adopted for the subsequent vapor-phase calculations.EPM2 was used as a representative model for the finite-size analysis; the other potentials were compared only at \(N=1024\), so identical size dependence is not assumed. The inset shows the signed relative deviation from \(D_{\mathrm{ref}}\), with \(\pm5\%\) and \(\pm10\%\) error limits.

To place the sampling used in the present calculations in context, Liang and Tsai obtained their molecular-dynamics transport coefficients by averaging \(100\) statistically independent trajectories of \(60\)--\(140~\mathrm{ns}\), corresponding to a total sampling time on the order of \(10~\mu\mathrm{s}\) per state point\cite{liang2010prediction}. In the present work, \(3~\mathrm{ns}\) production trajectories were used, with convergence assessed from the stability of the MSD-based diffusion estimates and, in the vapor region, their consistency with the VACF results.

Figure~\ref{fig:V-CO2.N}(b) compares the six interaction models at the same state point using \(N=1024\). Under the present sampling protocol, the MSD-based values of \(D\) show smaller absolute deviations from \(D_{\mathrm{ref}}\) than the corresponding VACF-based estimates for all six models. The MSD was therefore adopted as the primary estimator of \(D\) in the subsequent calculations, while the VACF was retained as a complementary consistency check in the dilute-vapor region. Based on the MSD results, EPM2, ZD, and Zhu yielded the three smallest absolute relative deviations at the screening state and were therefore selected for the complete \(1~\mathrm{atm}\) isobar.

\begin{figure}[!htb]
\centering
\includegraphics[width=0.68\linewidth]{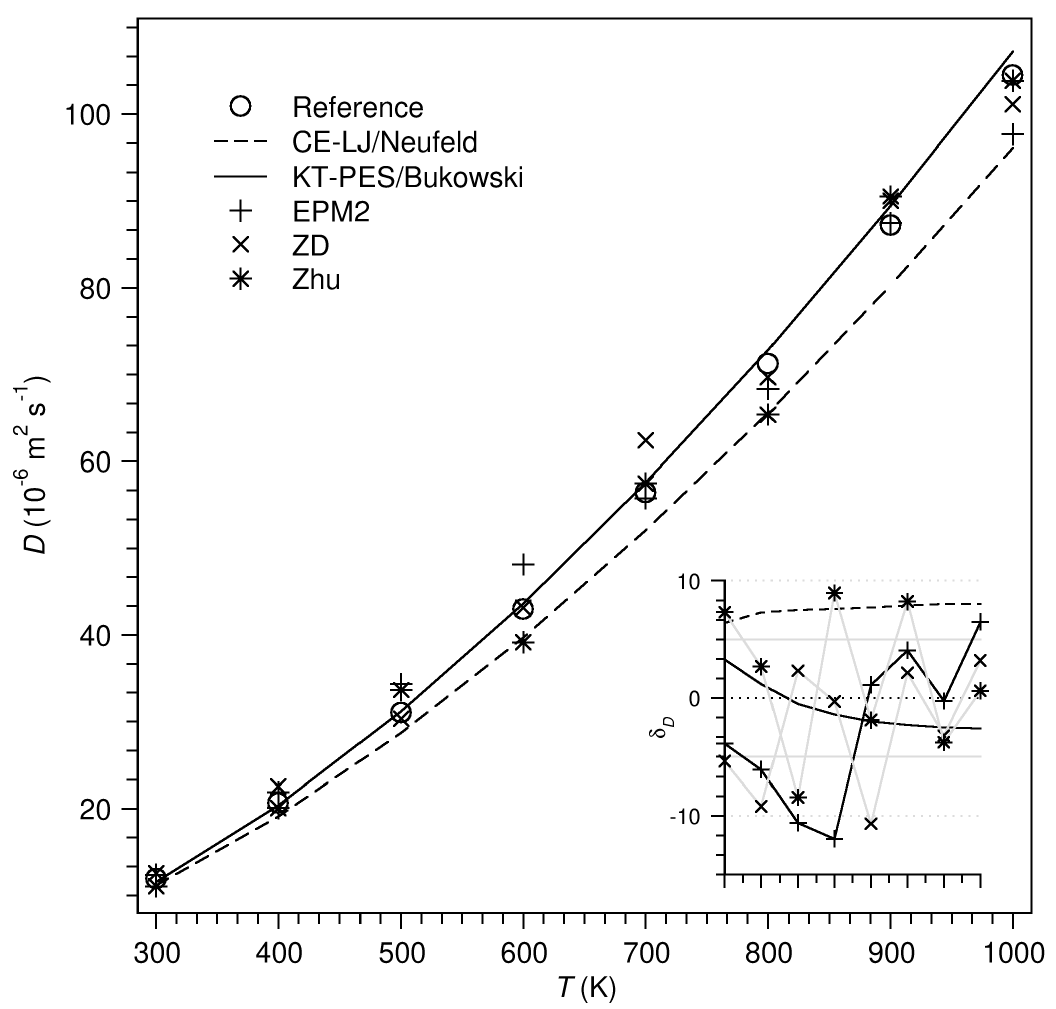}
\caption{Self-diffusion coefficient of vapor CO$_2$ along the \(1~\mathrm{atm}\) isobar (\(300\)--\(1000~\mathrm{K}\)) for \(N=1024\). MSD results for EPM2, ZD, and Zhu are compared with experimental data from Liang and Tsai\cite{liang2010prediction} and with the independent CE-LJ/Neufeld and KT-PES/Bukowski estimates. The inset shows the signed relative percentage error, \(\delta_D\).}
\label{fig:isobar.1atm}
\end{figure}

The transferability of these three interaction models is examined in Figure~\ref{fig:isobar.1atm}. All molecular dynamics results shown in this figure were obtained from the MSD. The three models reproduce the strong monotonic increase of \(D\) with temperature observed in the experimental reference data over the complete \(300\)--\(1000~\mathrm{K}\) interval. Their relative performance, however, varies with temperature, demonstrating that agreement at the \(300~\mathrm{K}\) screening state does not guarantee uniform accuracy over the entire thermodynamic path.

To quantify the overall performance along each thermodynamic path,we report the mean absolute relative deviation,\(\overline{|\delta_D|}\), defined as the mean of\(\lvert\delta_D\rvert\) over all state points. ZD gives the lowest value,\(\overline{|\delta_D|}=4.55\%\), followed by Zhu(\(5.24\%\)) and EPM2 (\(5.56\%\)). The corresponding maximum absolute relative deviations are \(10.68\%\), \(8.96\%\), and\(11.96\%\), respectively. Thus, no single interaction model is uniformly the most accurate at every temperature. Rather, the results show that the performance of the interaction models remains state-dependent even within the dilute-vapor region, making the complete isobar a more stringent test of model transferability than an isolated state point.

Figure~\ref{fig:isobar.1atm} also provides an independent theoretical assessment of the magnitude and temperature dependence of the self-diffusion coefficient. The Chapman--Enskog calculation based on the Neufeld collision-integral correlation systematically underestimates \(D\) over the entire temperature range. Its absolute relative deviation increases from approximately \(6.4\%\) at \(300~\mathrm{K}\) to \(8.0\%\) at \(1000~\mathrm{K}\), with \(\overline{|\delta_D|}=7.54\%\). The Lennard--Jones-based Chapman--Enskog approximation therefore captures the overall temperature dependence of \(D\), but exhibits a persistent quantitative bias relative to the experimental data.

Bock et al. obtained substantially closer agreement using classical trajectories based on the Bukowski CO$_2$--CO$_2$ potential energy surface. The absolute relative deviation remains below approximately \(3.3\%\) over the complete isobar, with \(\overline{|\delta_D|}=1.97\%\). Unlike the Chapman--Enskog estimate, the signed deviation changes from a slight underestimation at low temperature to a slight overestimation at higher temperature, without developing a large systematic bias. The resulting agreement provides an independent theoretical benchmark for both the magnitude and temperature dependence of \(D\).

The combined comparison among experiment, theoretical estimates, and molecular dynamics is particularly useful for the present purpose. The experimental data define the reference transport property, while the Bukowski-PES calculation shows that its temperature dependence can be reproduced independently with an accurate molecular description. Against these benchmarks, the molecular dynamics calculations allow the effects of system size, diffusion estimator, and interaction model to be examined explicitly. The results therefore support the use of the self-diffusion coefficient as a sensitive diagnostic observable for assessing the consistency and transferability of molecular dynamics trajectories. 

\subsection{Finite-size effects in dense \texorpdfstring{CO$_2$}{CO2}}

\begin{figure}[!htb]
\centering
\includegraphics[width=0.84\linewidth]{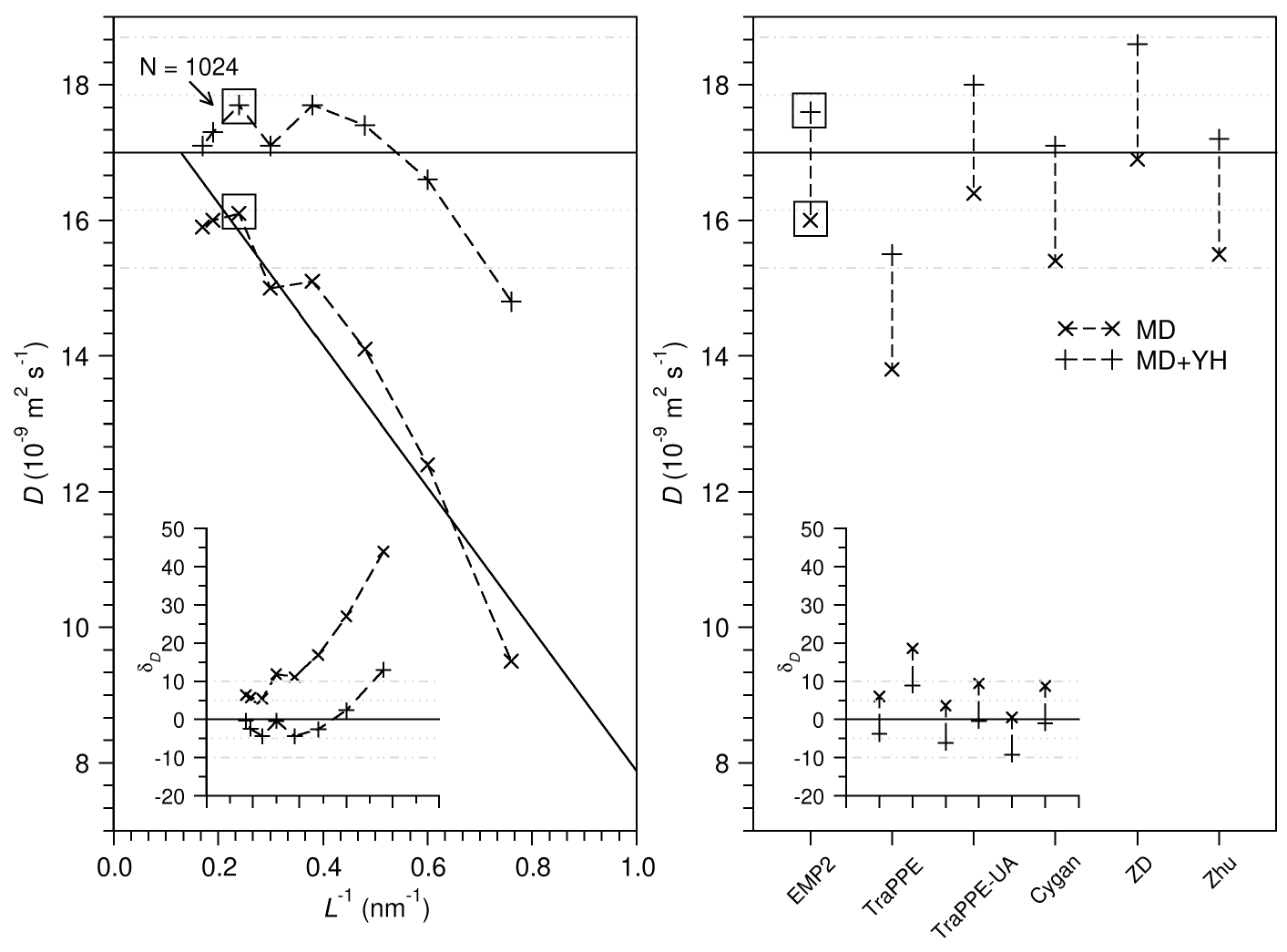}
\caption{Self-diffusion coefficient of supercritical CO$_2$ at \(450~\mathrm{K}\) and \(200~\mathrm{MPa}\). (a) Finite-size dependence of \(D\) for EPM2 as a function of \(L^{-1}\), before (MD) and after the Yeh--Hummer correction (MD+YH); the selected size \(N=1024\) is indicated. (b) Model dependence of \(D\) at \(N=1024\). All values were obtained from the MSD. The horizontal line denotes \(D_{\mathrm{ref}}\), and the insets show the signed relative percentage error, \(\delta_D\).}
\label{fig:yh}
\end{figure}

Figure~\ref{fig:yh}(a) examines the finite-size dependence of the self-diffusion coefficient at \(450~\mathrm{K}\) and \(200~\mathrm{MPa}\), using EPM2 as the reference interaction model. The uncorrected values of \(D\) exhibit a clear dependence on the inverse box length, consistent with the hydrodynamic finite-size behavior expected for dense molecular fluids and previously reported for CO$_2$\cite{moultos2016system}. Application of the Yeh--Hummer correction substantially reduces this dependence and moves the calculated diffusion coefficients toward the infinite-system limit.

The system-size criterion introduced in Eq.~\eqref{eq:Nmin_dense} provides a quantitative basis for the selection of \(N=1024\). The estimated minimum system sizes are \(N_{\min}\approx760\) at \(333~\mathrm{K}\) and \(20~\mathrm{MPa}\), and \(N_{\min}\approx947\) at \(450~\mathrm{K}\) and \(200~\mathrm{MPa}\). Thus, \(N=1024\) is the first common value in the sequence \(N=2^n\) satisfying the prescribed \(10\%\) finite-size tolerance at both representative state points. For \(N=1024\), the Yeh--Hummer contributions at these two states are approximately \(2.43\times10^{-9}\) and \(1.66\times10^{-9}~\mathrm{m^2\,s^{-1}}\), corresponding to about \(9.0\%\) and \(9.8\%\) of the respective reference diffusion coefficients. The explicit system-size dependence and the analytical criterion therefore lead consistently to the same choice of system size.

Figure~\ref{fig:yh}(b) shows that the finite-size contribution is large enough to affect the apparent ranking of interaction models at the same thermodynamic state. The Yeh--Hummer correction removes the leading hydrodynamic size dependence, so that the residual deviations from \(D_{\mathrm{ref}}\) provide a more direct assessment of the interaction model. For the subsequent dense-fluid calculations, Cygan and Zhu were retained among the high-performing models, whereas EPM2 was retained as a widely used reference model \cite{harris1995carbon,zhong2015molecular}. These three models were then applied, along the complete \(200~\mathrm{MPa}\) isobar and the \(333~\mathrm{K}\) isotherm.

\subsection{Dense-fluid self-diffusion}

\begin{figure}[!htb]
\centering
\includegraphics[width=0.84\linewidth]{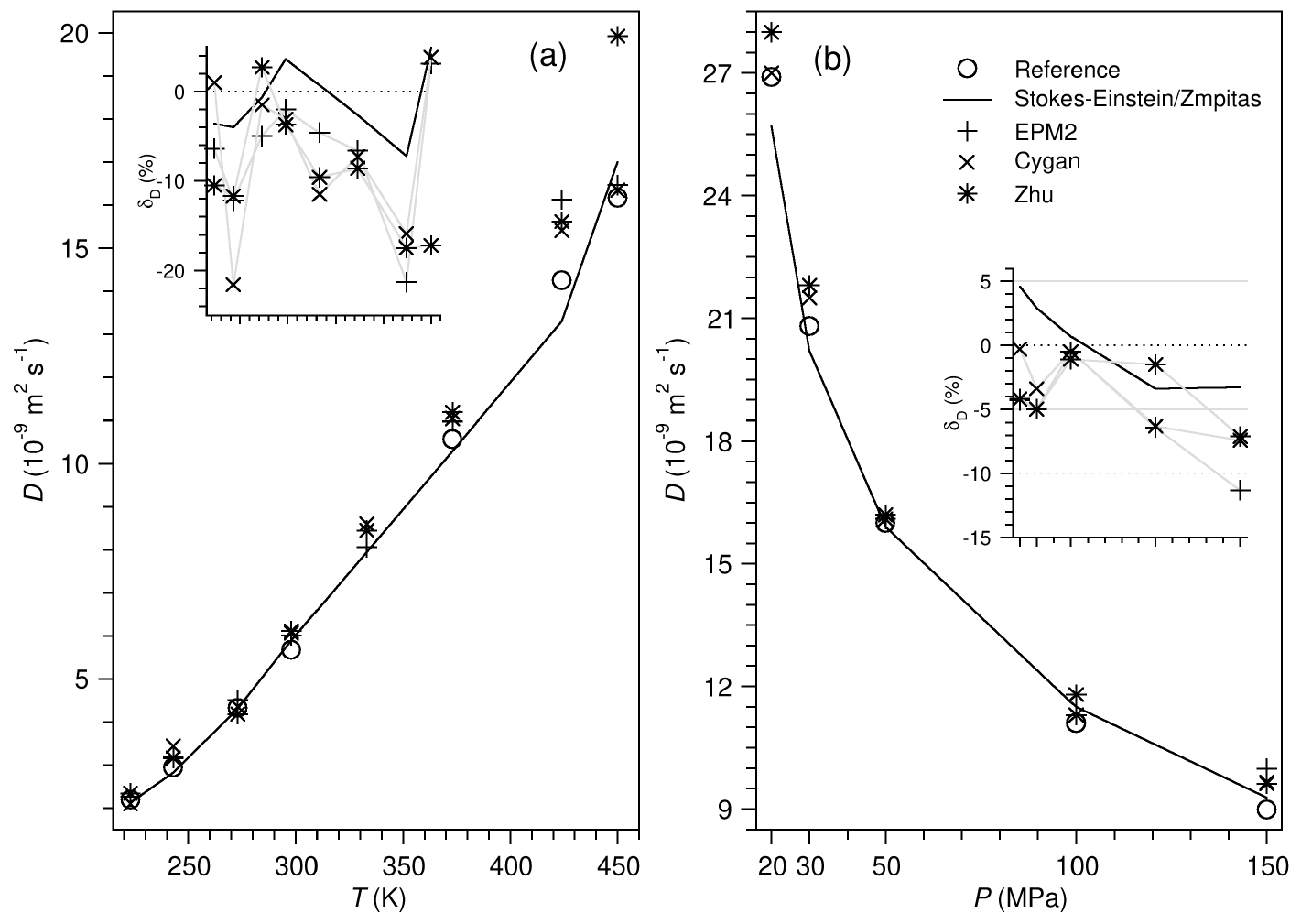}
\caption{Self-diffusion coefficient of dense-fluid CO$_2$ for \(N=1024\) using the EPM2, Cygan, and Zhu models with the Yeh--Hummer finite-size correction. (a) Temperature dependence along the \(200~\mathrm{MPa}\) isobar. (b) Pressure dependence along the \(333~\mathrm{K}\) isotherm. Molecular dynamics results are compared with reference data and with the modified Stokes--Einstein relation of Zmpitas and Gross, used without fitting to the present diffusion data. Insets show the signed relative percentage error, \(\delta_D\).}
\label{fig:isobar.200mpa}
\end{figure}

The transferability of EPM2, Cygan, and Zhu is examined in Figure~\ref{fig:isobar.200mpa}. All molecular dynamics values shown in this figure include the Yeh--Hummer finite-size correction. Figure~\ref{fig:isobar.200mpa}(a) shows the temperature dependence of \(D\) along the \(200~\mathrm{MPa}\) isobar, spanning compressed-liquid and supercritical states. The three interaction models reproduce the pronounced increase of molecular mobility with temperature, but their quantitative performance remains strongly state dependent.

Over the complete \(200~\mathrm{MPa}\) isobar, the mean absolute relative deviations are \(\overline{|\delta_D|}=7.65\%\), \(8.21\%\), and \(10.19\%\) for EPM2, Cygan, and Zhu, respectively. The corresponding maximum absolute relative deviations reach \(21.3\%\), \(21.6\%\), and \(17.5\%\). Therefore, removal of the leading finite-size contribution does not eliminate the state-dependent differences among the interaction models. Rather, it allows those differences to be distinguished from the systematic hydrodynamic bias associated with the finite simulation box.

Figure~\ref{fig:isobar.200mpa}(b) shows the pressure dependence of \(D\) along the \(333~\mathrm{K}\) isotherm from \(20\) to \(200~\mathrm{MPa}\). The self-diffusion coefficient decreases strongly with increasing pressure, reflecting the progressive reduction of molecular mobility as the fluid becomes denser. All three interaction models reproduce this trend, with smaller overall deviations than those observed along the \(200~\mathrm{MPa}\) isobar.

Along the \(333~\mathrm{K}\) isotherm, the mean absolute relative deviations are \(\overline{|\delta_D|}=5.35\%\), \(4.90\%\), and \(4.75\%\) for EPM2, Cygan, and Zhu, respectively. Their corresponding maximum absolute deviations are \(11.3\%\), \(11.5\%\), and \(9.6\%\). Together with the results along the \(200~\mathrm{MPa}\) isobar, these data show that no single interaction model is uniformly the most accurate over all thermodynamic states. Agreement at one state point therefore does not necessarily imply equivalent performance after transfer to a different temperature or density.

The modified Stokes--Einstein relation of Zmpitas and Gross \cite{zmpitas2021modified} provides an independent estimate of \(D\) for the dense-fluid region. In the present comparison, the original formulation was applied without fitting any parameter to the reference diffusion coefficients used in this work. For CO$_2$, the conventional normal-boiling-point molar volume \(V_{\mathrm{nbp}}=33.32~\mathrm{cm^3\,mol^{-1}}\), previously used in supercritical-fluid diffusion correlations \cite{mantell2004diffusion,bueno2001diffusion}, was used to evaluate the molecular size parameter required by the correlation.

With this parameterization, the Zmpitas--Gross estimate gives \(\overline{|\delta_D|}\approx3.79\%\) along the \(333~\mathrm{K}\) isotherm, with a maximum absolute deviation of approximately \(6.8\%\). Along the \(200~\mathrm{MPa}\) isobar, the corresponding mean and maximum absolute relative deviations are approximately \(5.26\%\) and \(10.6\%\), respectively. These values are comparable to, and on average smaller than, those obtained from the three molecular interaction models considered here.

This result is significant because the Zmpitas--Gross estimate does not use the present diffusion data as fitting targets. It therefore provides an external benchmark for the magnitude and thermodynamic dependence of \(D\), analogous to the role played by the Bukowski-PES classical-trajectory calculation in the dilute-vapor region. The agreement among experimental reference values, independent transport-property estimates, and the corrected molecular dynamics calculations supports the use of \(D\) as a sensitive observable for examining both numerical consistency and model transferability.

\section{Conclusions}

A controlled procedure for determining the self-diffusion coefficient of CO$_2$ from molecular dynamics trajectories was evaluated over dilute-vapor, compressed-liquid, and supercritical conditions. The results establish \(D\) as a sensitive quality-assessment observable for molecular dynamics trajectories, capable of revealing the effects of system size, interaction model, diffusion estimator, and hydrodynamic finite-size bias. Direct finite-size tests in the vapor region and the Yeh--Hummer criterion in the dense-fluid region independently support the use of \(N=1024\), with the latter corresponding to a prescribed finite-size contribution below \(10\%\).

Across the vapor and dense-fluid thermodynamic paths, the selected interaction models reproduce the main dependence of \(D\) on temperature and pressure, although their relative accuracy remains state dependent. Independent estimates provide an additional and useful benchmark: the classical-trajectory calculation based on the Bukowski CO$_2$--CO$_2$ potential energy surface reproduces the vapor-phase experimental reference values with a mean absolute relative deviation of \(1.97\%\), whereas the modified Stokes--Einstein relation of Zmpitas and Gross, applied without fitting to the present diffusion data, gives deviations of approximately \(3.79\%\) along the \(333~\mathrm{K}\) isotherm and \(5.26\%\) along the \(200~\mathrm{MPa}\) isobar.

These results support the use of the self-diffusion coefficient as a sensitive dynamical observable for examining the numerical consistency and transferability of molecular dynamics trajectories. The same strategy may provide a complementary validation route for machine-learned interatomic potentials, for which accurate energies and forces do not necessarily guarantee the reproduction of long-time transport behavior.

\section*{Acknowledgments}
The authors acknowledge the High Performance Computing Center at Universidad San Francisco de Quito (USFQ) for providing the computational resources used in this work.

\renewcommand{\bibfont}{\small}
\bibliographystyle{elsarticle-num}
\bibliography{references}

\end{document}

\maketitle

This Supplementary Information provides the equations and numerical
parameters used for the external estimates of the CO$_2$ self-diffusion
coefficient reported in the main manuscript. The dilute-vapor
calculations comprise the Chapman--Enskog approximation with the
Neufeld collision integral and the classical-trajectory estimate based
on the Bukowski CO$_2$--CO$_2$ potential energy surface. The
dense-fluid calculation uses the modified Stokes--Einstein relation of
Zmpitas and Gross. No additional molecular-dynamics results are
introduced here. The signed relative deviation, \(\delta_D\), and the
mean absolute relative deviation, \(\overline{|\delta_D|}\), follow the
definitions used in the main manuscript.

\section{Dilute-vapor theoretical estimates}
\label{sec:vapor}

\subsection{CE-LJ/Neufeld approximation}

For dilute CO$_2$ at \(1~\mathrm{atm}\), the Chapman--Enskog
self-diffusion coefficient was evaluated using the Lennard--Jones
collision-integral formulation\cite{poling2001properties}. In the units
used in the numerical implementation,

\begin{equation}
D_{\mathrm{CE}}
=
\frac{0.0018583\,T^{3/2}}
     {p\,\sigma^2\,\Omega_D(T^*)}
\left(\frac{2}{M}\right)^{1/2},
\label{eq:CE}
\end{equation}

where \(D_{\mathrm{CE}}\) is obtained in
\(\mathrm{cm^2\,s^{-1}}\), \(T\) is in K, \(M\) is the molar mass in
\(\mathrm{g\,mol^{-1}}\), \(p\) is in atm, and \(\sigma\) is in
\(\text{\AA}\). For CO$_2$,
\(M=44.0098~\mathrm{g\,mol^{-1}}\),
\(\sigma=3.941~\text{\AA}\), and
\(\varepsilon/k_{\mathrm B}=195.2~\mathrm{K}\) were used.

The reduced temperature is

\begin{equation}
T^*
=
\frac{T}{\varepsilon/k_{\mathrm B}},
\label{eq:Tstar}
\end{equation}

and the diffusion collision integral was evaluated using the
Neufeld--Janzen--Aziz correlation~\cite{neufeld1972empirical},

\begin{align}
\Omega_D(T^*) ={}&
\frac{1.06036}{(T^*)^{0.15610}}
+0.19300\,\exp(-0.47635T^*)
\nonumber\\
&+1.03587\,\exp(-1.52996T^*)
+1.76474\,\exp(-3.89411T^*).
\label{eq:Neufeld}
\end{align}

The calculation was performed at
\(T=300,400,\ldots,1000~\mathrm{K}\) and \(p=1~\mathrm{atm}\).
Relative to the experimental reference values tabulated by Liang and
Tsai\cite{liang2010prediction}, the CE-LJ/Neufeld approximation gives
\(\overline{|\delta_D|}=7.54\%\).

\subsection{KT-PES/Bukowski classical-trajectory estimate}

The KT-PES/Bukowski estimate corresponds to the classical-trajectory
calculations of Bock et al.~\cite{bock2002calculation}, based on the
CO$_2$--CO$_2$ potential energy surface of Bukowski
et al.~\cite{bukowski1999intermolecular}. The diffusion coefficient was
evaluated from the tabulated effective transport cross sections \(S'\),
which weight binary collision outcomes according to their effectiveness 
in relaxing the molecular translational flux, rather than representing 
a purely geometric collision area, according to

\begin{equation}
D_{\mathrm{BB}}
=
\frac{k_{\mathrm B}T}
     {n\,m\,\bar{v}\,S'},
\label{eq:Bock}
\end{equation}

where

\begin{equation}
n
=
\frac{p}{k_{\mathrm B}T},
\qquad
\bar{v}
=
4\left(
\frac{k_{\mathrm B}T}{\pi m}
\right)^{1/2},
\label{eq:BockAux}
\end{equation}

\(m=M/N_{\mathrm A}\) is the molecular mass and \(n\) is the number
density.

For
\(T=\{300,400,500,600,700,800,900,1000\}~\mathrm{K}\),
the effective transport cross sections (S') reported by Bock et al.~\cite{bock2002calculation} 
from classical-trajectory calculations on the CO$_2$--CO$_2$ potential energy surface of 
Bukowski et al.~\cite{bukowski1999intermolecular} used in the
calculation were

\begin{equation}
\begin{aligned}
S' = \{&
37.392,\ 32.569,\ 29.769,\ 27.967,\\
&26.711,\ 25.781,\ 25.057,\ 24.474
\}\,\text{\AA}^{2}.
\end{aligned}
\label{eq:Sprime}
\end{equation}

The tabulated \(S'\) values were converted from \(\text{\AA}^{2}\) to
\(\mathrm{m^2}\) in the numerical evaluation. No parameter was adjusted
to the experimental diffusion coefficients. The resulting
self-diffusion coefficients give
\(\overline{|\delta_D|}=1.97\%\) relative to the experimental reference
values over the \(300\)--\(1000~\mathrm{K}\) interval.

\section{Dense-fluid modified Stokes--Einstein estimate}
\label{sec:dense}

For the dense-fluid region, the modified Stokes--Einstein relation
proposed by Zmpitas and Gross\cite{zmpitas2021modified} was evaluated
using its original residual-entropy formulation. The residual entropy 
quantifies the departure of the fluid entropy from that of an ideal gas 
at the same temperature and density. The reduced residual
entropy is

\begin{equation}
s^\#
=
\frac{s^{\mathrm{res}}}{R},
\label{eq:sres}
\end{equation}

where \((s^{\mathrm{res}})\) is the molar residual entropy, (R) is the universal 
gas constant, and \((s^\#)\) is dimensionless. The  residual-entropy correction function is

\begin{equation}
f(s^\#)
=
-\ln(-a s^\#)\,\exp(s^\#)
-b\sin(c s^\#)\,\exp(d s^\#),
\label{eq:fsres}
\end{equation}

with the original parameters

\begin{equation}
(a,b,c,d)
=
(2.11,14.0,0.12,2.18).
\label{eq:ZGpars}
\end{equation}

Following Zmpitas and Gross~\cite{zmpitas2021modified}, who modify the 
classical Stokes--Einstein relation through the residual-entropy 
correction described above, the diffusion coefficient is then

\begin{equation}
D_{\mathrm{modSE}}
=
\frac{k_{\mathrm B}T}
     {3\pi\eta d_{\mathrm{eff}}}
\exp\!\left[f(s^\#)\right].
\label{eq:modSE}
\end{equation}

Here, \((D_{\mathrm{modSE}})\) is the diffusion coefficient predicted by the 
modified Stokes--Einstein relation, \((k_{\mathrm B})\) is the Boltzmann 
constant, (T) is the absolute temperature, \[(\eta)\] is the dynamic viscosity, 
\((d_{\mathrm{eff}})\) is the effective molecular diameter, and \((f(s^\#))\) is 
the residual-entropy correction function defined above.

Following the original molecular-size prescription of Zmpitas and
Gross, the effective diameter was calculated from the conventional
normal-boiling-point molar volume as

\begin{equation}
d_{\mathrm{eff}}
=
\left(
\frac{V_{\mathrm{nbp}}}
     {1~\text{\AA}^{3}\,\mathrm{molecule}^{-1}}
\right)^{\beta/3}
\text{\AA},
\qquad
\beta=0.71.
\label{eq:deff}
\end{equation}

For CO$_2$, the normal-boiling-point molar volume used in these diffusion correlations,
\(V_{\mathrm{nbp}}=33.32~\mathrm{cm^3\,mol^{-1}}\), previously used in
supercritical-fluid diffusion correlations
\cite{mantell2004diffusion,bueno2001diffusion}, corresponds to

\begin{equation}
\begin{aligned}
V_{\mathrm{nbp}}
&=
55.3292~\text{\AA}^{3}\,\mathrm{molecule}^{-1},
\\
d_{\mathrm{eff}}
&=
2.58523~\text{\AA}.
\end{aligned}
\label{eq:CO2diameter}
\end{equation}

No parameter was adjusted to the reference diffusion coefficients used
in the present work. Residual entropies were evaluated using the HEOS
equation of state implemented in CoolProp 8.0.0
\cite{bell2014pure}. The viscosity values were taken from the NIST
Chemistry WebBook\cite{nistWebbook}, whenever available, and from
CoolProp 8.0.0 for the state points for which the
corresponding NIST values were unavailable.

Using the original parameterization without adjustment to the present
diffusion data, the modified Stokes--Einstein relation gives
\(\overline{|\delta_D|}=3.79\%\) along the \(333~\mathrm{K}\) isotherm
and \(\overline{|\delta_D|}=5.26\%\) along the
\(200~\mathrm{MPa}\) isobar.

\renewcommand{\bibfont}{\small}
\bibliographystyle{elsarticle-num}
\bibliography{supplementary-references}